\documentclass[nolinenumbers]{ametsocV6.1}
\nolinenumbers

\title{Methodological choices and error modeling in triple collocation validation of significant wave height: Application to satellite altimeters, in situ data, and the NORA3 hindcast\thanks{This work has been submitted to the Journal of Atmospheric and Oceanic Technology. Copyright in this work may be transferred without further notice.}}

\authors{Fabien Collas,\aff{a,b}\correspondingauthor{Fabien Collas, fabienc@met.no}
Patrik Bohlinger,\aff{a}
Ad Stoffelen,\aff{c}
Øyvind Breivik,\aff{a,b}
Birgitte R Furevik,\aff{a,b}
}

\affiliation{\aff{a}{Norwegian Meteorological Institute, Bergen, Norway}\\
\aff{b}{University of Bergen, Bergen, Norway}\\
\aff{c}{KNMI, De Bilt, The Netherlands}}

\abstract{\textit{Triple collocation} (TC) is a widely applied method for quantifying measurement errors among three independent, collocated systems, such as satellite altimeters, in situ platforms, and numerical models, without implicitly assuming that any single system represents the ground truth. \newline
However, the method relies on several explicit assumptions, and its accuracy depends entirely on methodological choices at key processing steps that determine whether these assumptions are satisfied. Specifically, the selection of both the collocation criteria and the underlying error model directly affects the results, while mismatches in spatial and temporal resolution introduce representativeness errors that must be actively mitigated to avoid biased variance estimates.  This study aim to clarify the impact of such methodological choices, by applying TC to significant wave height ($H_\mathrm{s}$) data from the ESA sea state CCI version 4, CMEMS in situ TAC, and the NORA3 wave hindcast. \newline
We demonstrate that a rigorous collocation strategy ensures all three systems represent the same sea state. We identify and quantify a system-dependent relationship between $H_\mathrm{s}$ magnitude and measurement error variance, and introduce an alternative error model that better satisfies TC assumptions by correcting for this heteroscedasticity. Additionally, spatial variance analysis is used to characterize and mitigate representativeness errors. Implementing these combined steps leads to a continuous, functional estimate of error variance across a range of observed $H_\mathrm{s}$ values. \newline
All methods are implemented in the open-source python package, wavy (github.com/bohlinger/wavy).}

\begin{document}

\maketitle

%
%
%
%
%
%

%








\section{Introduction}

The validation of models of significant wave height against observations is critical to ensuring accurate assessments of sea state. This process typically involves comparing model outputs to a reference dataset. However, it is essential to recognize that this reference measurement is not free of errors which can affect validation results. \citet{Stoffelen_1998} developed \textit{Triple Collocation} (TC) which allows the estimation of the variance of the random error, as well as the biases, in each of three independent collocated datasets, without the need to specify a dataset that serves as the ground truth. Since then, TC has been effectively applied across various geophysical variables, including wind components \citep{Stoffelen_1998}, soil moisture \citep{Gruber_2016}, sea surface salinity \citep{Hoareau_2018}, precipitation \citep{Alemohammad_2015}, and significant wave height \citep{Caires_2003,Janssen_2007,Abdalla_2011,Dodet_2022}. \citet{Vogelzang2022} extends the analysis to quintuple collocation, providing a formal derivation of the errors inherent to TC error estimates. \newline

The successful application of the general TC error model requires that several key assumptions are met. In addition to the independence of the measurements and their representation of a common ground truth, these include unbiased measurement errors, independence of errors from the true value, absence of cross-correlation between errors, and homoscedasticity, that is, a constant error standard deviation across the range of the dataset. This relation of the measurements to the ground truth, as well as the specific assumptions on the errors, define the TC error model. Processing steps are often necessary to ensure that these assumptions and thus the error model, are satisfied.\newline

The process of matching measurements from different sources in space and time, called collocation, is one critical step in meeting these assumptions. The goal is that all sources should represent the same truth, in our case a sea state. For significant wave height ($H_\mathrm{s}$), dynamic collocation, i.e., rejection of observations that deviate too much from, typically, the model value, as described by \citet{Dodet_2025} and first applied in \citet{Janssen_2007}, is commonly used. Although this method has been compared to other collocation strategies in the context of validation of altimeter data with in situ data \citep{Dodet_2025}, its specific impact within TC remains unclear. Other factors, such as collocation distance and model location, have also been discussed \citep{Abdalla_2011}, but a comprehensive evaluation is lacking. \newline

Previous studies \citep{Abdalla_2011, Dodet_2022} have shown that TC results depend on the value of $H_\mathrm{s}$, indicating a dependence between the expected error variance and the ground truth and, as a consequence, heteroscedasticity. Although this violates key assumptions of the method, no systematic correction has yet been developed to address this issue. \newline

Finally, cross-correlation of errors is ideally accounted for when one measurement system has a coarser resolution than the others and there is a need to estimate the error variance at this coarser resolution, for example in data assimilation applications \citep{Stoffelen_1998}. Common correction strategies include smoothing all measurements to the coarsest resolution \citep{Janssen_2007} or directly estimating the cross-correlation to adjust error estimates. While direct estimation of cross-correlation have been applied to variable such as wind \citep{Vogelzang_2011} and sea surface salinity \citep{Hoareau_2018}, to our knowledge, no such studies exist for $H_\mathrm{s}$. For significant wave height, most studies rely on smoothing observations to the model's resolution \citep{Janssen_2007, Abdalla_2011, Dodet_2022}. \newline

\citet{Gruber_2016} provides a comprehensive overview of the impact of violating TC assumptions. \citet{yilmaz2014evaluation} specifically investigates the effects of error cross-correlation and error dependence on the ground truth using real data, while \citet{Zwieback_2012} examines these impacts with simulated data. However, few impact studies exist for addressing these issues or understanding their consequences in real-world applications to significant wave height measurements. \newline

In this paper, we seek to address these challenges by exploring how methodological choices, such as the collocation method, error modeling, and cross-correlation correction, affect the uncertainty estimates from TC of significant wave height measurements derived from satellite altimeters, in situ measurements, and model data. We offer a comprehensive evaluation of various collocation approaches, comparing static against dynamic methods, varying maximum collocation distances. Additionally, we analyze heteroscedasticity, through the dependency of the error to $H_\mathrm{s}$, and consider alternatives to the standard error model to correct for it. By comparing approaches from the literature regarding resolution discrepancies among the three systems, we aim to propose diagnostics and guidelines for effectively applying the TC method. Furthermore, we implement these methods into an open-source Python package, “wavy”\footnote{\url{https://github.com/bohlinger/wavy}} \citep{Bohlinger_2019}, to enhance accessibility and reproducibility in the field.

\section{Data}\label{sec:data}

\subsection{NORA3 wave hindcast}

The NORA3 wave hindcast \citep{Breivik_2022} is based on WAM model cycle 4.7 \citep{Komen_1994} with a modified parametrization. It has wind forcing from both the ERA5 reanalysis \citep{Hersbach_2020} and the NORA3 wind hindcast \citep{Haakenstad_2021}. The model has a nominal spatial grid size of 3 km and covers a domain that includes the North Sea, Norwegian Sea, Barents Sea and Arctic Sea, with data available for the period from 1960 to 2025. It provides significant wave height estimates hourly.

\subsection{CMEMS In Situ TAC Multiyear}\label{subsec:insitu}

\begin{figure}[t]
  \centering
  \includegraphics[width=\linewidth]{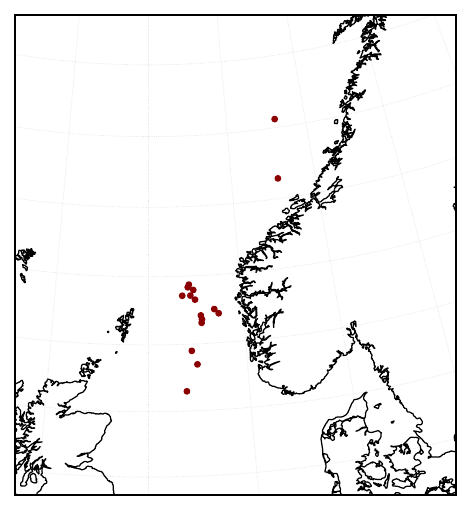}
  \caption{Location of the in situ stations (indicated by dark red markers).}
  \label{fig:map}
\end{figure}

For in-situ measurements of significant wave height, we obtained data from the Copernicus Marine Environment Monitoring Service (CMEMS) In Situ Thematic Assembly Centre (In Situ TAC). We utilized a multiyear product that undergoes specific quality control procedures before release, the Global Ocean - Delayed Mode Wave product \citep{cmems_wave_2025}. Stations closer than 50 km from the coast and at locations where the water depth is less than 50 m were excluded from the analysis. Selected data corresponds to 16 stations, primarily situated in the North Sea (see Figure~\ref{fig:map}), measuring over a period from 2014 to 2024. The dataset consists of observations from different measurement systems. In particular, ten of the stations employ Miros radars \citep{gronlie1984miros}: Granefeltet, Gullfaks-C, Kvitebjørn, Oseberg-A, Sleipner-A, Snorre-A, Snorre-B, Troll-A, Troll-B, and Visundfeltet. The Miros instruments are known to exhibit increased measurement errors when wind speed is below 2 $\mathrm{m}\,\mathrm{s}^{-1}$, which is why we excluded observations under these conditions from the analysis\footnote{\url{https://www.miros-group.com/miros-wave-current-radar-update-more-accurate-wave-measurements-during-low-wind-conditions/}}.

\subsection{ESA sea state CCI v4}

For satellite observations, we use version 4 of the European Space Agency's (ESA) Climate Change Initiative (CCI) sea state dataset \citep{Piolle2026}, which provides significant wave height measurements spanning from 1992 to 2024. This version incorporates inter-calibrated measurements from various altimeter missions, ensuring consistency and reliability \citep{dodet2020sea}, and features an estimated sampling interval of approximately 6 km. For our domain of interest and missions the median we calculated is 6.3 km, and that is what we will consider for the rest of the study. For our analysis, we selected Level 3 data, which integrates measurements from all participating altimeter missions and retains only quality-controlled data points. Missions included for our period of interest are: Saral, Jason-2, Jason-3, Cryosat-2, Sentinel-3 A and Sentinel-3 B. Additionally, we focus on the significant wave height variable denoised using the Empirical Mode Decomposition (EMD) method \citep{quilfen2021denoising}. 

\section{Triple collocation}

TC was originally developed by \citet{Stoffelen_1998}. For this manuscript we adapted the formulation from \citet{Dodet_2022}. In TC, we consider three independent measurements of significant wave height ($x$,$y$,$z$), and a ground truth $t$. The TC error model can be generalized by introducing $X=x^{\lambda}$, $Y=y^{\lambda}$, $Z=z^{\lambda}$, and $T=t^{\lambda}$ where $\lambda=1$ results in the conventional error model. These power transforms of the initial variables are assumed to have a linear relation with the truth also raised to the power $\lambda$, as well as additive random errors ($\epsilon_X$, $\epsilon_Y$, $\epsilon_Z$). The error model takes the familiar form, 
\begin{align}
	X &= T + \epsilon_X,  \nonumber \\
	Y &= a_Y T + b_Y  + \epsilon_Y,\label{eq:tc} \\
	Z &= a_Z T + b_Z + \epsilon_Z. \nonumber
\end{align}
Here, $(a_Y$, $a_Z)$ and $(b_Y$, $b_Z)$ are constant multiplicative and additive biases, respectively. One variable, $X$, is the reference for convenience of notation and hence considered calibrated, hence $a_X \equiv 1$ and $b_X \equiv 0$. We note that the TC error model uniquely obtains mutual differences in bias and scaling, in our case with respect to $X$.\newline

Assume also that for all three data sets $i \in \{X,Y,Z\}$ the following holds,
\begin{align}
    \langle\epsilon_i\rangle &= 0, \nonumber \\
    \langle\epsilon_i T\rangle &= \langle\epsilon_i\rangle \langle T\rangle = 0, \\
    \langle\epsilon_X \epsilon_Y\rangle &= \langle\epsilon_X \epsilon_Z\rangle = \langle\epsilon_Y \epsilon_Z\rangle = 0, \nonumber \\
    \epsilon_i & \,\,\mbox{is homoscedastic} \nonumber.
\end{align}
Here, $\langle \cdot \rangle$ is the expectation operator.
Now, the variance of the random error of each instrument can be expressed explicitly as
\begin{align}
    &\langle\epsilon_{X}^{2}\rangle = C_{X} - \frac{C_{XY}C_{XZ}}{C_{YZ}}, \nonumber \\
    &\langle\epsilon_{Y}^{2}\rangle = C_{Y} - \frac{C_{YX}C_{YZ}}{C_{XZ}}, \\
    &\langle\epsilon_{Z}^{2}\rangle = C_{Z} - \frac{C_{ZX}C_{ZY}}{C_{XY}}. \nonumber  
\end{align}
Here $C_{ij}$ denotes the covariance between data sets $i$ and $j$, with $i,j \in \{X,Y,Z\}$. In addition, the multiplicative biases $a_Y$, $a_Z$ can be written 
\begin{align}
a_Y &= \frac{C_{YZ}}{C_{XZ}}, \\
a_Z &= \frac{C_{YZ}}{C_{XY}}. \nonumber
\end{align}
We use the multiplicative bias estimates to calibrate measurements $Y$ and $Z$ relative to $X$ \citep{Gruber_2016},
\begin{align}
	Y^X &= \frac{Y-\langle Y \rangle}{a_Y} + \langle X \rangle, \nonumber \\
            &= T + \frac{\epsilon_Y}{a_Y}, \\ \nonumber\\
	Z^X &= \frac{Z-\langle Z \rangle}{a_Z} + \langle X\rangle, \nonumber \\
            &= T + \frac{\epsilon_Z}{a_Z}.  \nonumber
\end{align}

The Root Mean Square Error (RMSE) and Scatter Index (SI) which are commonly used to assess the quality of the data sets, are derived from the estimates of the variance of error. For all $i \in \{X,Y,Z\}$ we have 
\begin{equation}
    \mathrm{RMSE}(i) = \sqrt{\langle\epsilon_i^2\rangle}
\end{equation}
and
\begin{equation}
    \mathrm{SI}(i) = \frac{\mathrm{RMSE}(i)}{\langle i\rangle}.
\end{equation}
Other metrics, such as the signal-to-noise ratio \citep{Gruber_2016} or the correlation with the true signal $T$ \citep{mccoll2014extended}, can also be estimated using triple collocation, but are not presented in this study. They are, however, implemented in the wavy package for user to explore.

\section{Collocation methods and their impact on triple collocation outcomes}

In this section, we describe our approach to collocating in situ measurements, altimeter measurements, and model outputs. Collocation is performed by defining a maximum spatial separation (collocation distance) and a temporal window around each in situ measurement. This allows us to pair each in situ measurement with the nearest altimeter measurement within these constraints. For each resulting pair, the model output is collocated at both the altimeter and in situ locations, selecting the closest available model value in space and time. \newline

\begin{figure}[t]
  \centering
  \includegraphics[width=\linewidth]{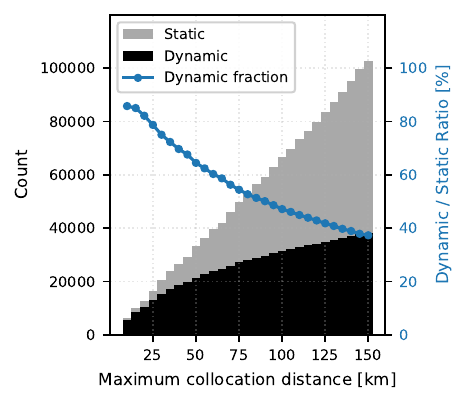}
  \caption{Total number of collocated triplets (left axis) as a function of the maximum collocation distance for the static collocation (gray bars) and the dynamic collocation (black bars). The blue line (right axis) represents the dynamic fraction, defined as the percentage of baseline static triplets retained after applying the dynamic filter.}
  \label{fig:nb_triplets}
\end{figure}

We consider two collocation strategies: static collocation, where all triplets within the defined spatial and temporal windows are retained, and dynamic collocation (\citet{Janssen_2007}, denoted as such in \citet{Dodet_2025}), where triplets are further filtered to exclude cases where the model values at the in situ and altimeter locations differ by more than $5\%$ at a given instance. This ensures that the model represents similar sea states at both locations, while dynamical cases tend to be rejected. This analysis excludes $H_\mathrm{s}$ values below 0.5 m for any source, as satellite altimeters are known to exhibit higher errors in this range \citep{Dodet_2022}. Values above 7.5 m are also excluded due to the scarcity of such data (approximately 1\% of the total) and increased uncertainty regarding whether a linear relationship between the different measurement systems holds at these extremes. As mentioned in section~\ref{sec:data}\ref{subsec:insitu}, triplets for which wind speed exceeds 2 $m.s^{-1}$ are not included. Figure~\ref{fig:nb_triplets} shows the number of triplets depending on the collocation strategy and distance, alongside the fraction of triplets kept when applying the dynamic collocation. The number of available triplets varies from 6387 at 15~km to 102604 at 150~km for static collocation. It also shows that when the maximum collocation distance is below 30~km, more than 75\% of the triplets are retained, while above 90 km, it is less than half. 

\begin{figure*}[t]
  \centering
  \includegraphics[width=\textwidth]{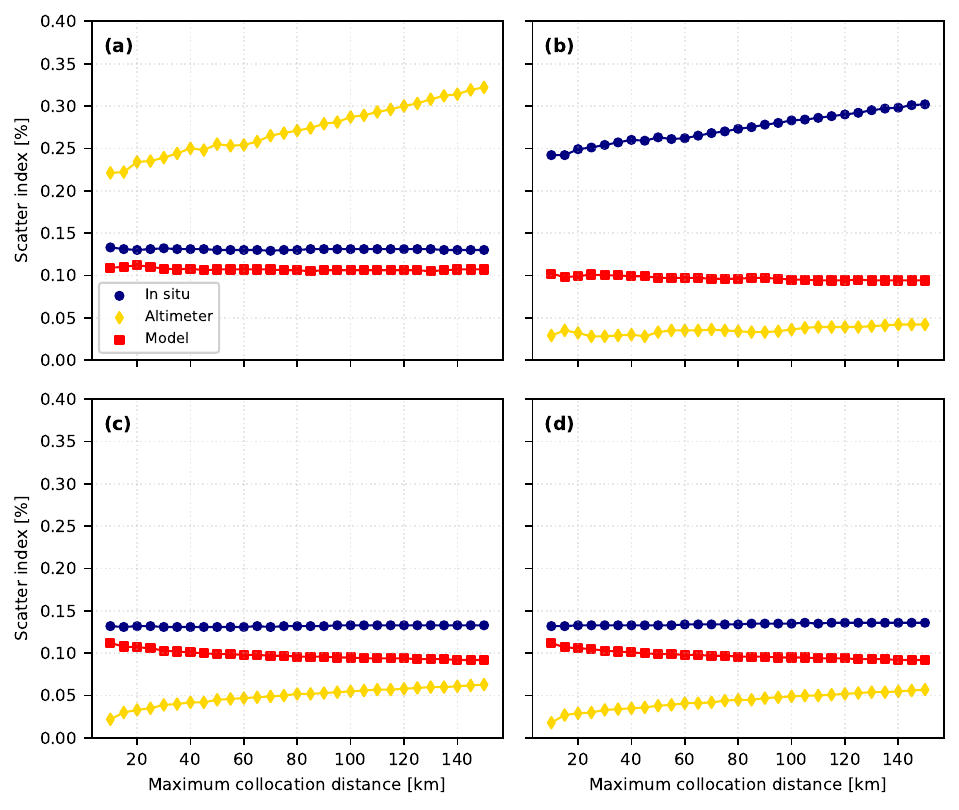}
  \caption{Scatter index (SI) obtained with triple collocation applied to in situ, altimeter, and model data as a function of the maximum collocation distance for 
  (a) model at in situ location with static collocation, 
  (b) model at satellite location with static collocation, 
  (c) model at in situ location with dynamic collocation, and 
  (d) model at satellite location with dynamic collocation.}
  \label{fig:dynamic_col}
\end{figure*}

The impact of these choices on the triple collocation results is shown in Figure~\ref{fig:dynamic_col}, which presents the scatter index (SI) for varying collocation distances (10-150 km), model grid point at in situ or altimeter location, and collocation methods (static or dynamic). As our in situ data is available at a 10-minute frequency, the temporal window around each in situ measurement is set at plus or minus 5 minutes. Since each in situ value represents a 20-minute average of surface elevation, we first shifted the timestamps to align with the midpoint of the observation period, ensuring more accurate temporal collocation with the other datasets. In static collocation (Figure~\ref{fig:dynamic_col} (a)), the SI for each measurement system is minimized when the model is co-located with that system, while the SI for the other system increases with collocation distance, reflecting increased spatial decorrelation. In contrast, dynamic collocation (Figure~\ref{fig:dynamic_col} (b)) yields consistent SI values regardless of model location and reduces the sensitivity to collocation distance, as the model is constrained to represent similar sea states at both locations. Although dynamic collocation could potentially favor the model, due to the filtering applied, we observe that it does not significantly reduce the estimated model error. However, we note that the model error tends to decrease slightly with increasing collocation distance under dynamic collocation (Figure~\ref{fig:dynamic_col} (c) and (d)), while the altimeter SI continues to increase with larger collocation radius, which is consistent with \citet{Abdalla_2011}. This might be due to the model not resolving some of the spatial variability of the sea state; this will be discussed further in section~\ref{sec:r2}\ref{subsec:spatial_variance}.

Further analysis reveals that the triplets rejected by the dynamic collocation filter do not correspond to specific $H_\mathrm{s}$ ranges. We also find that the difference between the model at the in situ and altimeter locations correlates well with the difference between the in situ and altimeter measurements. While some cases with relatively larger differences between in situ and altimeter measurements than between model values at both locations are retained, the spread of these differences is significantly reduced when applying the filter. This suggests that the filter primarily removes sea states with real high spatial variability, according to both the model and the observations, as intended. Notably, a small proportion of triplets where the measurements do not capture the same sea state can impact heavily the results of triple collocation, as illustrated in Figure~\ref{fig:dynamic_col} (a) and (c). For example, at small maximum collocation distance of 15 km, filtering out just 15\% of the dataset reduces the SI for the altimeter from 22\% (without filtering) to 3\% (with dynamic collocation). Conversely, in Figure~\ref{fig:dynamic_col} (b), where no filtering is applied but the model is taken at the altimeter location, the SI for the altimeter at this collocation distance is 3.5\%, which is similar to the result obtained with dynamic collocation. 

To balance error minimization and data availability, we restrict the maximum collocation radius to 25 km. Indeed, at this distance, the sample obtained with dynamic collocation is of about 13000 triplets, which allows to perform further analysis, with robust results. This value may be adjusted depending on the characteristics of specific datasets and the locations of in situ stations.

\section{Heteroscedasticity and mitigating effects}

\subsection{Diagnostic and correction for heteroscedasticity}

Triple collocation assumes that measurement errors are homoscedastic and independent of the underlying truth. However, for significant wave height, these assumptions may not hold. Here, we diagnose and mitigate heteroscedasticity in the error structure.

\begin{figure*}[t]
  \centering
  \includegraphics[width=\textwidth]{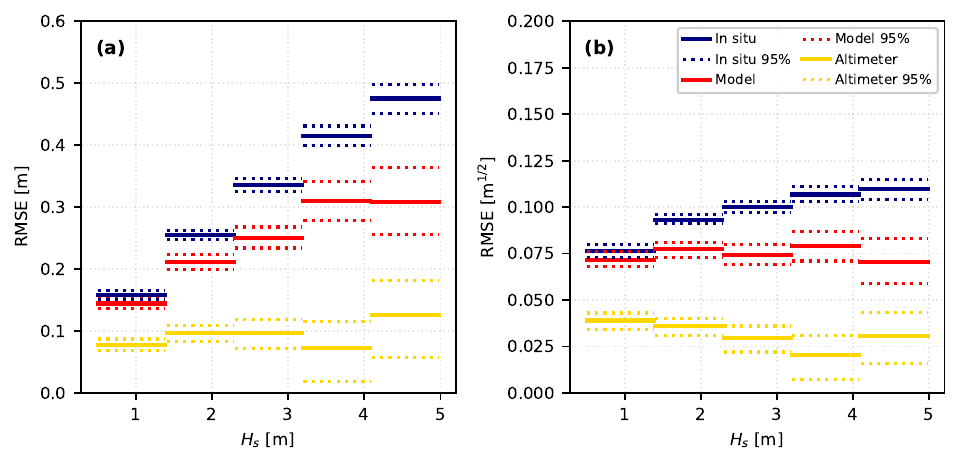}
  \caption{Triple collocation RMSE estimates as a function of significant wave height bin ranges for the (a) regular error model, and (b) square root error model. Solid horizontal bars denote mean bootstrap estimates while dotted lines show the corresponding 95\% confidence intervals for in situ (blue), model (red), and satellite altimeter (gold) data tracks.}
  \label{fig:heteroscedasticity}
\end{figure*}

\begin{table}[t]
    \centering
    \caption{\label{tab:tc_overall} Triple collocation estimated RMSE and mean absolute relative difference of the RMSE (MARD) for both the regular and square root error models.}
    \begin{tabular}{lcccc}
        \hline
          & \multicolumn{2}{c}{Regular error model} & \multicolumn{2}{c}{Square root error model} \\ 
        \cline{2-3} \cline{4-5}
          & RMSE & MARD & RMSE & MARD \\ 
        \hline
        in situ   & 0.309 $m$  & 32.6 \% & 0.095 $m^{\frac{1}{2}}$ & 10.9 \% \\ 
        satellite & 0.092 $m$  & 16.8 \% & 0.033 $m^{\frac{1}{2}}$ & 16.5 \% \\ 
        model     & 0.251 $m$  & 21.1 \% & 0.079 $m^{\frac{1}{2}}$ & 5.6 \%  \\ 
        \hline
    \end{tabular}
\end{table}

Triplets are selected using a maximum collocation distance of $25$~km, with the model data taken at the in situ location and dynamic collocation applied. To ensure robust error estimates, outliers are excluded based on the differences between each pair of calibrated measurement systems, using the square root of significant wave height ($\sqrt{H_\mathrm{s}}$). Data points are identified as outliers if the pairwise difference in $\sqrt{H_\mathrm{s}}$ exceeds four standard deviations. The triplets are then grouped into equally spaced $H_\mathrm{s}$ intervals: [0.5, 1.4], [1.4, 2.3], [2.3, 3.2], [3.2, 4.1], and [4.1, 5]. Altimeter measurements, which have the lowest RMSE (see Table~\ref{tab:tc_overall}), are used as the reference for assigning triplets to these intervals, thereby reducing bias in the data partitioning. We acknowledge that using the altimeter as the reference introduces some uncertainty in the bin boundaries, on the order of the altimeter's RMSE (approximately 0.1 m), which may affect the results. Alternatively, combining all three measurement systems can yield an improved estimate of the true $H_\mathrm{s}$, as described by \citet{yilmaz2012objective}, thereby reducing further potential biases. However, in our analysis, we found that this approach produced results very similar to those obtained using the altimeter as the reference, and thus did not justify the added complexity. No interval is defined for $H_\mathrm{s} \ge 5$ m to ensure a minimum sample size of approximately 1,000 triplets per bin, as recommended by \citet{Dodet_2022}. Triple collocation is performed separately for each interval. The analysis is repeated 1000 times using bootstrap resampling, yielding average RMSE and $95\%$ confidence intervals. \newline

The results presented in Figure~\ref{fig:heteroscedasticity}, (a) reveal a clear dependency between RMSE and significant wave height ($H_\mathrm{s}$), with RMSE for both the model and in situ measurements increasing significantly as $H_\mathrm{s}$ rises. Specifically, the RMSE for the hindcast ranges from 14 cm when $H_\mathrm{s}$ is between 0.5 m and 1.4 m, to 31 cm when $H_\mathrm{s}$ is between 4.1 m and 5 m. This violates the assumptions of homoscedasticity and error independence from the true signal. \newline
The standard error model, corresponding to (\ref{eq:tc}) with $\lambda=1$, is thus not valid anymore. To accomodate for this, we adjust the error model to consider $\sqrt{H_\mathrm{s}}$ rather than $H_\mathrm{s}$, hence considering now (\ref{eq:tc}) with $\lambda=0.5$. This value aim to reflect the physical quadratic relation between wind and wave growth. In addition, with this model, retrieving the variance of error for measurement $i \in \{x,y,z\}$ is relatively straightforward, as it is  then approximated as (neglecting terms of $\mathcal{O}(\epsilon^3)$ and higher): 
\begin{equation}
    \langle(i-t)^2\rangle \approx 4\langle\epsilon_{i^{0.5}}^2\rangle\langle t\rangle. \label{eq:tc_sqrt_to_regular}
\end{equation}
This error model will be denoted as the square root error model for the rest of the study. \newline

Figure~\ref{fig:heteroscedasticity}, (b) shows the results of applying the triple collocation to bins of significant wave height using the square root error model. The same triplets and $H_\mathrm{s}$ bins are used as in the regular error model analysis. The resulting RMSE is notably flatter across $H_\mathrm{s}$, particularly for the model, indicating a reduction in the dependency of error variance on significant wave height. 
To quantitatively assess the impact of the square root error model on heteroscedasticity, we calculated an overall RMSE, on all values of $H_\mathrm{s}$ ranging from 0.5 m to 5 m using triple collocation. These RMSE values for each $H_\mathrm{s}$ bin were then compared to the overall RMSE by computing their relative differences. The absolute values of these differences were averaged for each error model, yielding what we define as the mean absolute relative difference of the RMSE (MARD). A lower MARD indicates reduced heteroscedasticity, i.e., more uniform error variance across significant wave height. As shown in Table~\ref{tab:tc_overall}, the relative difference in RMSE is significantly reduced for both in situ and model data when using the square root error model, confirming decreased heteroscedasticity. In contrast, the altimeter data exhibited a lower MARD with the regular error model, and the square root transformation did not further reduce heteroscedasticity for this system. 

\subsection{Comparison with other error models}

\begin{figure}[t]
  \centering
  \includegraphics[width=\linewidth]{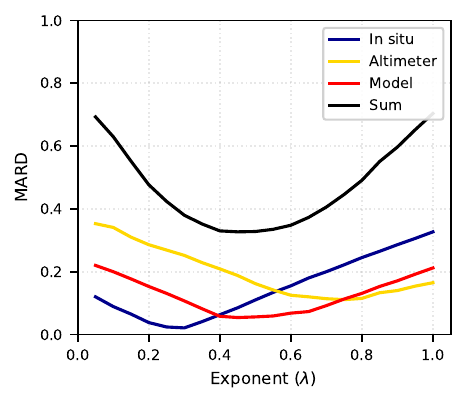}
  \caption{Mean Absolute Relative Difference of the RMSE (MARD) as a function of exponent $\lambda$ for each measurement system and their sum.}
  \label{fig:mard_exponant} 
\end{figure}

Table~\ref{tab:tc_overall} shows that the square root error model does not reduce heteroscedasticity equally across the different measurement systems. To address this, we tested the general error model described in (\ref{eq:tc}) with values of $\lambda$ ranging from 0.1 to 1. The standard error model ($\lambda=1$) and the square root error model ($\lambda=0.5$) are hence included in this comparison.  
For each system, we evaluated the MARD as a function of $\lambda$ (Figure~\ref{fig:mard_exponant}), as well as the sum of MARDs across all three systems.

As shown in Figure~\ref{fig:mard_exponant}, the model data achieves minimum MARD near $\lambda=0.5$, the in situ measurements near $\lambda=0.3$, and the altimeter data near $\lambda=0.8$. This indicates that the optimal transformation to reduce heteroscedasticity differs among the systems, with the altimeter being nearly linear and the model favoring the square root. The minimum sum of MARDs across all systems occurs for $\lambda$ in the range 0.4-0.6, suggesting that the square root transformation provides a reasonable compromise. 

The findings imply that the error structure is indeed sensor-dependent, likely reflecting differences in measurement physics and processing. As discussed previously, the physical relationship between the wind and wave growth motivated our choice of $\lambda=0.5$. This value most effectively reduces heteroscedasticity for the model, which is primarily governed by this relationship. However, within the triple collocation framework, it is not possible to use a system-specific exponent for each measurement, since all three systems must be transformed to a common unit for consistent comparison. Therefore, we select $\lambda=0.5$, which not only has a strong physicial basis but also minimizes the sum of MARDs across the different systems and allows straightforward back-transformation of RMSE values to the original measurement scale. However, this approach may not fully capture the error structure for all systems, particularly for the altimeter and in situ measurements, where alternative transformations might be slightly more appropriate. Nevertheless, overall, the square root error model much improves compared to the standard TC error model ($\lambda=1$). 

\section{Representativeness error and its impact on triple collocation results} \label{sec:r2}

\subsection{Assessing representativeness error using spatial variance analysis} \label{subsec:spatial_variance}

When two of the three measurements, $x$ and $y$, have higher resolution than the third measurement $z$, the finer resolution of $x$ and $y$ determines the true variance T, while system Z actually does not resolve the smallest scales in T. System $z$ is penalized for this in TC by inflating its error by adding the true variance missed \citep{Vogelzang_2021}. If one is interested in the genuine error properties of $z$ on the scales resolved by $z$, then a modification is needed.

One approach to prevent spatial resolution differences is to smooth the measurements $x$ and $y$ to align their resolution with that of $z$, as discussed by \citet{Abdalla_2011} and \citet{Dodet_2022}. \newline

Another approach involves to introduce cross-correlation in $x$ and $y$ errors, resulting in $\langle\epsilon_x\epsilon_y\rangle \ne 0$, and to estimate this cross-correlation, commonly referred to as spatial representativeness error and denoted $r^2$. Various methods have been employed to determine $r^2$. These include utilizing an additional independent measurement to resolve this unknown error \citep{Vogelzang_2021}, employing calibration constant estimates \citep{Hoareau_2018}, or analyzing the differences in the power spectra of the measurements to assess disparities in the resolutions of the processes captured by each measurement \citep{Vogelzang_2011}. In this study, we utilize spatial variance analysis \citep{vogelzang2015spatial}, and more specifically the difference between the spatial variances of the altimeter and the model, to estimate $r^2$, following \citet{Vogelzang2022}. We present a method for translating spectral analysis results to spatial variance estimates in the appendix, showing that, when comparing the altimeter measurements and the model, it yields estimates of $r^2$ of the same order. \newline

\begin{figure*}[t]
  \centering
  \includegraphics[width=\textwidth]{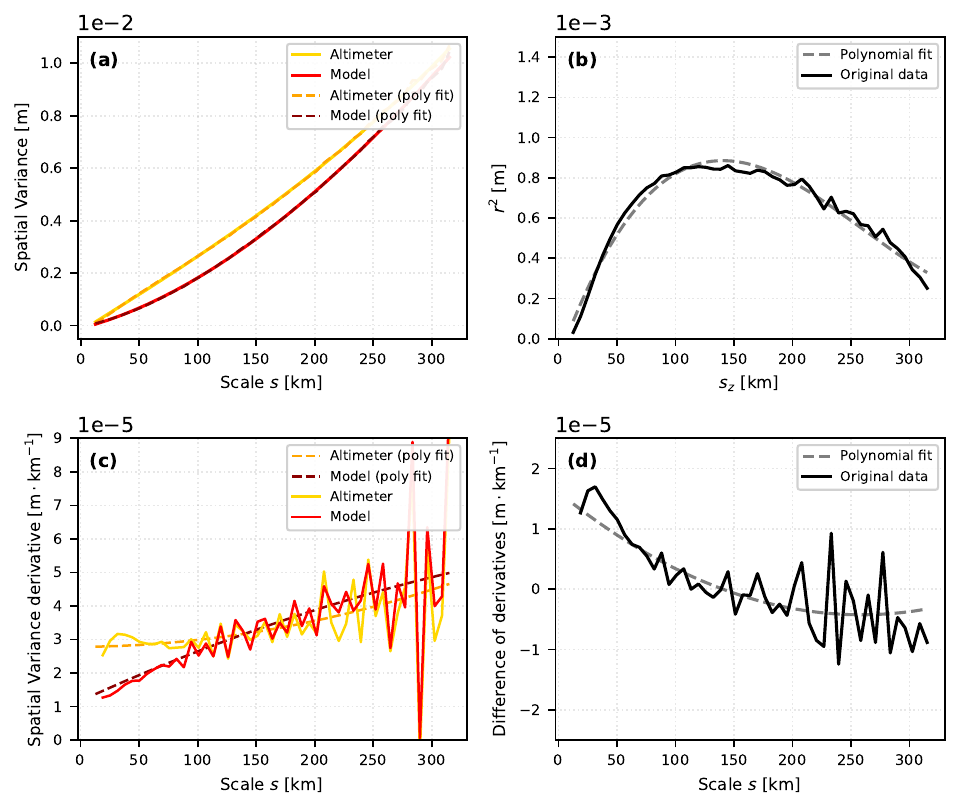}
  \caption{(a) Spatial variance for the collocated model and satellite altimeter data, and respective polynomial fit, (b) Estimated $r^2$ as a function of $s_{z}$ threshold, (c) Derivatives of the spatial variances (d) Difference of the spatial variance derivatives. All spatial variances and respective derivatives are weighted by the calibration constants.}
  \label{fig:spatial_variance}
\end{figure*}

We compare the spatial variance of the square root of the significant wave height between the model and satellite altimeter measurements. To achieve this, we collocate the nearest model values, both temporally and spatially, with the along-track measurements from the satellite altimeter. Each track is divided into block samples of $n$ consecutive values, corresponding to a spatial scale of approximately $n \times 6.3$ km. Samples with missing values are excluded from the analysis. For both the satellite altimeter and model datasets, we compute the variance for each block sample of size $n$, and average the result over all samples, repeating this for values of $n$ ranging from $2$ to $50$. This process yields spatial variances for both datasets across scales ranging from approximately 12.6 to 315 km for each altimeter mission, and the average spatial variance for each scale across all missions is computed (Figure~\ref{fig:spatial_variance} (a)). We denote the spatial variance of a measurement $i$ at a scale $s$ as $V_s(i)$. The Saral mission was excluded from this analysis, as no tracks with 50 consecutive measurements were available in the region and period of interest.
The representativeness error $r^2$ is due to the correlated high-resolution signals commonly resolved by both the altimeter and in situ measurements, which the model fails to capture. The scale where the model stops resolving processes that the altimeter continues to measure will be denoted $s_z$. Consequently, we estimate $r^2$ as the difference in spatial variances between the satellite altimeter and model measurements, at the scale $s_{z}$ (Figure~\ref{fig:spatial_variance} (b)). The difference is weighted by the calibration constants as the spatial variances are calculated directly on the non-calibrated measurements: 

\begin{equation}
    r^2 = \frac{1}{a_{Y}^2} V_{s_{z}}(Y) - \frac{1}{a_{Z}^2} V_{s_{z}}(Z)
\end{equation}

To determine $s_{z}$, we utilize the derivatives of the spatial variances $\dfrac{dV_s(i)}{ds}$, which represent how spatial variance varies across different scales. Before computing the derivatives, we fit a polynomial function of degree $3$ to both spatial variances; this approach does not significantly alter the $r^2$ estimate but considerably reduces the noise in the derivatives. Importantly, the polynomial fit is applied only to the spatial variances, and all subsequent calculations of the derivatives and $r^2$ are based on these fitted functions. \\
We select $s_{z}$ as the scale at which a minimum difference between these derivatives, also weighted by the calibration constant, occurs: 

\begin{equation}
    s_{z} = \underset{s}{\mathrm{argmin}}\left(\left|\frac{1}{a_{Y}^2} \dfrac{dV_{s}}{ds}(Y) - \frac{1}{a_{Z}^2} \dfrac{dV_{s}}{ds}(Z)\right|\right)
\end{equation}

The difference between the derivatives, shown in Figure~\ref{fig:spatial_variance} (d), crosses 0 at $s_{z}=143$ km, resulting in an estimated $r^2$ of $0.0009$ m. This result is obtained from an initial third-degree polynomial fit to the spatial variances. As illustrated in Figure~\ref{fig:spatial_variance} (c), the location of the crossing point at $s_z$, appears consistent between the fitted and raw data. However, at larger spatial scales, the derivatives become increasingly noisy and the results obtained with the polynomial fit may not fully capture the underlying behavior of the derivatives. 

\begin{figure}[t]
  \centering
  \includegraphics[width=\linewidth]{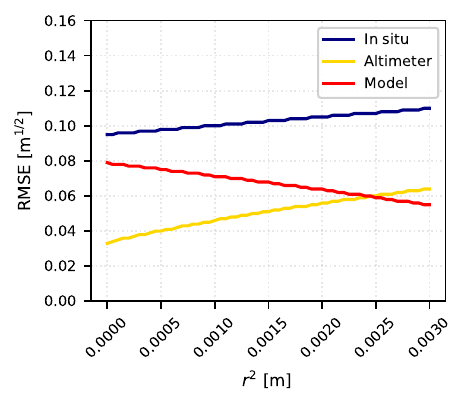}
  \caption{Triple collocation RMSE estimates as a function of the value of $r^2$.}
  \label{fig:impact_r2}
\end{figure}

The representativeness error is then reintroduced into the estimates for the variance of error, following the approach of \citet{Stoffelen_1998}. This error is used to correct the covariance terms between in situ and satellite measurements ($C_{XY}$): 
\begin{align}
    &\langle\epsilon_{X}^{2}\rangle = C_{X} - \frac{(C_{XY}-r^2)C_{XZ}}{C_{YZ}} \nonumber \\
    &\langle\epsilon_{Y}^{2}\rangle = C_{Y} - \frac{(C_{YX}-r^2)C_{YZ}}{C_{XZ}} \\ \label{eq:var_r2}
    &\langle\epsilon_{Z}^{2}\rangle = C_{Z} - \frac{C_{ZX}C_{ZY}}{C_{XY}-r^2} \nonumber  
\end{align}
This correction increases the variance estimate of the highest resolution measurements, and conversely decreases the variance estimate of the coarsest resolution measurement as illustrated in Figure~\ref{fig:impact_r2}.  \\
The calibration constants are also corrected as follows:
\begin{align}
a_Y &= \frac{C_{YZ}}{C_{XZ}} \\
a_Z &= \frac{C_{YZ}}{C_{XY}- r^2} \nonumber
\end{align}
Since the $r^2$ and the calibration constants are interdependent, the calculations for both are performed iteratively until convergence is achieved. 

Note that the representativeness error application effectively penalizes the highest resolution systems and presents the TC errors on the scales resolved by the coarsest resolution system, usually the model. These obtained errors can subsequently be used in model data assimilation. We further recall that if the representativeness error is not applied, then the errors are obtained for the medium resolution system, in this case the altimeter. Details resolved by the in-situ measurements, but neither by the altimeter nor the model are part of the in-situ error in TC. 

\subsection{Adjusted estimate for the representativeness error} \label{subsec:adj_r2}

We have estimated the representativeness error, assuming that both in situ and altimeter measurements (respectively $x$ and $y$) resolve some higher-resolution processes, that the model fails to resolve. We can formalize this by separating the true signal $T=\sqrt{t}$ into two additive components. On one hand, we have $T_Z=\sqrt{t_z}$, which represents the true signal at the resolution resolved by the model. On the other hand, $T_{XY}=\sqrt{t_{xy}}$, which represents the part of the true signal of higher resolution that both the in situ and altimeter can resolve but the model can not. This updates our initial error model described in (\ref{eq:tc}), which we consider here calibrated, as follows. 
\begin{align}
	X &= T_{XY} + T_Z + \epsilon_X,  \nonumber \\
	Y &= T_{XY} + T_Z + \epsilon_Y, \\
	Z &= T_Z + \epsilon_Z. \nonumber
\end{align}
When calculating the difference of the spatial variances of two of the measurements, say $y$ and $z$ (respectively, altimeter and model) at some scale $s$, what we actually calculate is the following: 
\begin{equation}
    V_{s}(Y) - V_{s}(Z) = V_{s}(T_{XY}) + 2\mbox{Cov}_s(T_{XY},T_Z) + V_{s}(\epsilon_Y) - V_{s}(\epsilon_Z) \label{eq:spat_var_diff}
\end{equation}
where $\mbox{Cov}_s(\cdot,\cdot)$ stands for the spatial covariance at scale $s$, and assuming that $\mbox{Cov}_s(\epsilon_Y,T_{XY})=\mbox{Cov}_s(\epsilon_Y,T_{Z})=\mbox{Cov}_s(\epsilon_Z,T_Z)=0$.

$r^2$ is currently estimated by evaluating (\ref{eq:spat_var_diff}) for $s=s_z$, which means that, as it is, it contains the difference of the spatial variance of the error of $y$ and $z$: $V_{s_z}(\epsilon_Y) - V_{s_z}(\epsilon_Z)$. But we defined the representativeness error as the correlation of the errors of $\epsilon_X$ and $\epsilon_Y$ due to the true signal $T_{XY}$ of higher resolution that both $X$ and $Y$ resolve but not $Z$. With our notations, it means the $r^2$ formula is the following: 
\begin{align}
    r^2 &= V_{s_z}(Y) - V_{s_z}(Z) \label{eq:adjusted_r2} \\
    &= V_{s_z}(T_{XY}) + 2\mbox{Cov}_{s_z}(T_{XY},T_Z) \nonumber
\end{align}
The estimate for $r^2$ calculated in section~\ref{sec:r2}\ref{subsec:spatial_variance} might underestimate or overestimate the actual $r^2$ depending on the values of $V_{s_z}(\epsilon_Y) - V_{s_z}(\epsilon_Z)$. We will now estimate this difference in order to correct the $r^2$. \newline

We first notice that, from the definition of $T_{XY}$, all terms related to it in (\ref{eq:spat_var_diff}) are constant when $s \ge s_z$. Indeed, both measurements resolve the same processes from scale $s_z$ and beyond; hence, no variability from $T_{XY}$ is added to the spatial variance and covariance terms at these larger scales. This means that $V_{s}(Y) - V_{s}(Z)$ only varies with $V_s(\epsilon_Y) - V_s(\epsilon_Z)$ when $s\ge s_z$. If we assume in addition that the variance of the random errors $\epsilon_Y$ and $\epsilon_Z$ are spread equally across scales, meaning that $\dfrac{d\left(V_s(\epsilon_Y) - V_s(\epsilon_Z)\right)}{ds}$ is constant, it follows that $V_{s_z}(Y) - V_{s_z}(Z)$ increases or decreases linearly with $s$ when $s \ge s_z$. Estimating the linear trend of $V_{s}(Y) - V_{s}(Z)$ based on its values when $s \ge s_z$ provides an estimate for $V_{s}(\epsilon_Y) - V_{s}(\epsilon_Z)$ at all scales. The obtained trend can be removed from $V_{s}(Y) - V_{s}(Z)$, and evaluating the result at scale $s_z$ yields an adjusted estimate for $r^2$, following (\ref{eq:adjusted_r2}). Note that in practice, the spatial variance difference has to be weighted as described in section~\ref{sec:r2}\ref{subsec:spatial_variance}, hence the correction is done iteratively. 

\begin{figure}[t]
  \centering
  \includegraphics[width=\linewidth]{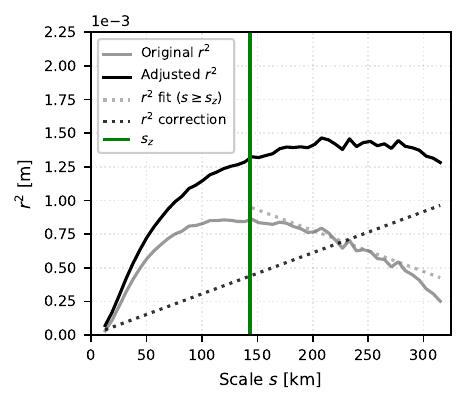}
  \caption{Adjustment of the representativeness error estimate ($r^2$) as a function of spatial scale $s$: original unadjusted $r^2$, $r^2 = V_{s}(T_{XY}) + 2Cov_{s}(T_{XY},T_Z) + V_s(\epsilon_Y) - V_s(\epsilon_Z)$ (solid gray line); adjusted $r^2$, $r^2_{\text{adjusted}} = V_{s}(T_{XY}) + 2Cov_{s}(T_{XY},T_Z)$ (solid black line); fitted $V_{s}(T_{XY}) + 2Cov_{s}(T_{XY},T_Z) + V_s(\epsilon_Y) - V_s(\epsilon_Z)$ for $s \ge s_z$ (dotted gray line); difference of the error variances $-V_s(\epsilon_Y) + V_s(\epsilon_Z)$ (dotted black line); $s_z$ (vertical green line).}
  \label{fig:r2_ajusted}
\end{figure}

Figure~\ref{fig:r2_ajusted} illustrates the effect of correcting the representativeness error. The lighter dotted curve shows the fitted trend of the error difference, based on previously estimated $r^2$ values, for scales resolved by both the model and the altimeter (i.e., scales above $s_z$, represented as the vertical green line). The darker dotted line represents the negative of this trend (excluding the intercept). To obtain the adjusted $r^2$, we add this correction, corresponding to the difference $V_s(\epsilon_Z)-V_s(\epsilon_Y)$ at each scale, to the origin $r^2$ estimates, represented as the gray line. The resulting adjusted $r^2$ as a function of scale $s$ is shown as the black line. At $s_z=140$ km (determined by iteratively applying the correction until convergence), the adjusted $r^2$ is $0.0013$ m. This new estimate indicates that the unadjusted $r^2$ was underestimating the true representativeness error. This finding aligns with the triple collocation results, which suggest that the altimeter error variance is lower than that of the model. Consequently, the spatial variance difference is negative, reducing the estimated $r^2$ if not accounted for. \newline

While the linear fit shown in Figure~\ref{fig:r2_ajusted} seems to miss some higher-order features, indicating that additional terms might be missing in (\ref{eq:spat_var_diff}), the approximation seems reasonable for our purpose. \newline

Finally, we note that all terms in (\ref{eq:spat_var_diff}) can, in principle, be estimated separately by computing $V_s(X-Y)$, although this is beyond the scope of the present study. 

\subsection{Impact of correcting RMSE estimates with representativeness error}

Once the representativeness error is estimated, it is incorporated into the RMSE estimates for correction, following (\ref{eq:var_r2}). As $r^2$ increases, the errors for both the satellite and the in situ measurements also rise, since these measurements are penalized for resolving higher-resolution processes, when evaluated on the coarse model scales. The reference resolution for the ground truth is now defined by the model's resolution, which causes the model's RMSE estimate to decrease as $r^2$ increases. Notably, at high values of $r^2$, the model's error can even become lower than that of the satellite measurement; however, this is not the case for the $r^2$ value we have estimated. \newline

\begin{figure}[t]
  \centering
  \includegraphics[width=\linewidth]{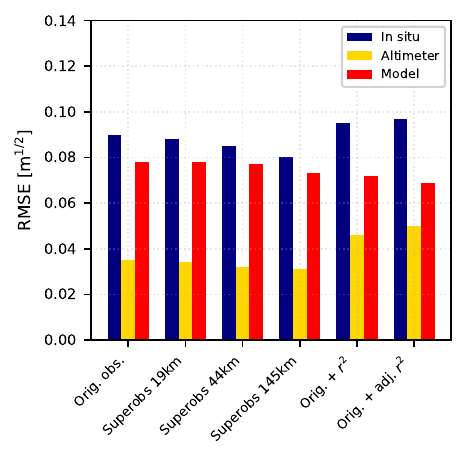}
  \caption{TC root-mean-square error (RMSE) comparison across varied data preparation configurations: original observations, superobservations (19~km, 44~km, and 145~km scales), original observations using unadjusted representativeness error ($r^2$), and original observation using adjusted representativeness error (adjusted~$r^2$).}
  \label{fig:comparison_r2_smooth}
\end{figure}

Considering the ground truth $t$ at the model's resolution aligns with the purpose of the smoothing approach utilized in \citet{Abdalla_2011}. We further produce super-observations from our data to compare both approaches. To achieve this, we follow \citet{Abdalla_2011}, considering the altimeter data to have a 6.3 km spatial resolution (the median distance between two consecutive altimeter measures for all satellite mission in our domain and period of interest) and averaging over blocks of consecutive observations to match a target scale. For the in situ data, we account for the wave group velocity, which, based on our data, is around 5.3 $\mathrm{m.s^{-1}}$, which gives an equivalent of about 6.4 km over a period of 20 minutes. Consequently, we also smooth the in situ data using blocks of consecutive data, similar to the altimeter. However, for the in situ measurements, we employ the square root of the average of the squared observations for smoothing, and we only include data every 20 minutes to prevent dependency between consecutive data points. We compute super-observations for different target resolutions, which are approximately, averaging between in situ and altimeter: 19 km, 44 km, and 145 km. The results of triple collocation applied to the data, without considering $r^2$, using super-observations at different resolution or correcting the RMSE with either regular or adjusted $r^2$ estimates, are presented in Figure~\ref{fig:comparison_r2_smooth}. The results reveal that, although the super-observation and the $r^2$ correction approaches have similar objectives, they may have different effects. \newline

Indeed, super-observations smooth both measurement noise, collocation noise and the true signal, leading to reduced error estimates for the in situ and satellite altimeter measurements, while the model random error remains unchanged, as also noted by \citep{Dodet_2022}. As smoothing brings the true signal closer to a common resolution across all three systems by reducing variance, the covariances between measurements are reduced and altered, which in turn affects all RMSE estimates. Our results show that, up to the target resolution of 145 km, expected to be resolved by all three measurement types, the in situ RMSE decreases to 0.080 $\mathrm{m^{\frac{1}{2}}}$ while the altimeter RMSE decreases to 0.032 $\mathrm{m^{\frac{1}{2}}}$. For the model, the RMSE is reduced to 0.073 $\mathrm{m^{\frac{1}{2}}}$ with super-observations, compared to the original data, which aligns with the intent of the $r^2$ correction to avoid penalizing the model for unresolved signal. Indeed, applying the adjusted $r^2$ correction, the model RMSE also decreases, but down to 0.069 $\mathrm{m^{\frac{1}{2}}}$. In contrast, the  $r^2$ correction increases the RMSE for the in situ and altimeter measurements to 0.097 $\mathrm{m^{\frac{1}{2}}}$ and 0.050 $\mathrm{m^{\frac{1}{2}}}$, respectively, penalizing their ability to resolve higher-resolution signals, which is an opposite result to the super-observation approach, as expected.

This divergence of the results, especially for the altimeter and in situ measurements, makes the choice of the approach, $r^2$ estimation or smoothing, critical for the end result of the validation process. We argue that $r^2$ estimation is more consistent with the TC framework as stated here, as it directly addresses and corrects the relevant term in the equations when an assumption is violated. However, users should keep in mind that this approach increases the random error of the high resolution system, relatively to the variability of the higher resolution processes they resolve better than the model \citep{Vogelzang_2021}. 

Importantly, the treatment of representativeness error should be guided by the specific objective of the analysis. If the goal is to estimate the error variance of the model at its native resolution, $r^2$ estimation is recommended. Conversely, if super-observations are to be used for data assimilation applications for example, smoothing is appropriate, although matching resolutions through smoothing can be challenging. Finally, if the aim is to assess the error variance at the highest possible resolution, neither smoothing nor $r^2$ estimation should be applied, and the reference resolution will correspond to that of the altimeter, the medium resolution system.

\subsection{Similar analysis for the temporal domain} \label{subsec:temporal_variance}

\begin{figure*}[t]
  \centering
  \includegraphics[width=\textwidth]{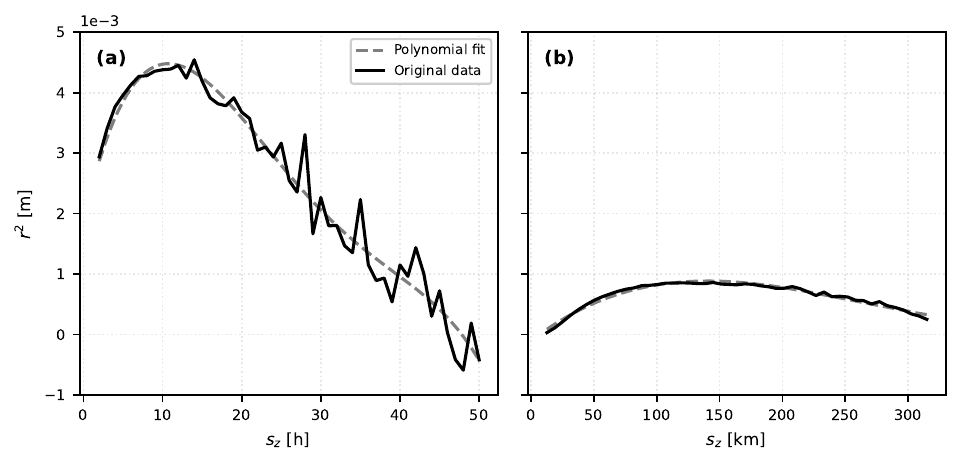}
  \caption{$r^2$ estimates (a) in the temporal domain, (b) in the spatial domain}
  \label{fig:r2_temporal_domain}
\end{figure*}

The representativeness error was defined as the cross-correlation between the errors of satellite altimeter and in situ measurements, reflecting their ability to resolve high-resolution processes that the model cannot capture. To explore this in the temporal domain, we applied the same spatial variance analysis (section~\ref{sec:r2}\ref{subsec:spatial_variance}) to collocated time series from in situ and model data at each station. The estimated $s_{z}$ was approximately 11 h, yielding a variance difference of 0.0045 m. Using the temporal-to-spatial domain conversion applied in the super observation approach, 11 hours corresponds to about 210 km, which is larger than $s_{z}$ used in spatial variance analysis, and correcting the RMSE estimates with a value of $r^2$ of 0.0045 would actually provide negative RMSE, so results obtained in the temporal domain diverge from the ones we obtained in the spatial domain as illustrated in Figure~\ref{fig:r2_temporal_domain}. This discrepancy may be due to the local nature of in situ measurements, which provide he highest spatial resolution. Consequently, true geophysical variations captured by the in situ system but not by the altimeter are attributed to the in situ error in the TC framework. While this effect should also be considered when calculating the variance difference between the in situ and model data, a detailed correction is beyond the scope of this study. 

\section{Final results of the triple collocation analysis: RMSE and Scatter Index functions}

As shown in the previous section, we address the RMSE estimates by applying a correction using the $r^2$ value. This leads to a constant estimate for the square root of significant wave height, across all values of $H_\mathrm{s}$. Transforming this RMSE back to represent actual $H_\mathrm{s}$ values, using (\ref{eq:tc_sqrt_to_regular}) yields a square root function for the RMSE that increases with $H_\mathrm{s}$, causing the scatter indices to decrease inversely with $\sqrt{H_\mathrm{s}}$. This finding contrasts with the results of \citet{Dodet_2022}, whose study indicates a linear trend in RMSE, leading scatter indexes to converge to constant values. 
We estimate that, for all values of $H_\mathrm{s}$, the altimeter product exhibits the lowest error, with scatter indexes ranging from 9.4\% for $H_\mathrm{s}$ = 1 m to 4.4\% for $H_\mathrm{s}$ = 5 m. In comparison, \citet{Dodet_2022} report a higher scatter index for an earlier version of the ESA sea state dataset, particularly at higher $H_\mathrm{s}$ values. Meanwhile, \citet{Abdalla_2011} find a scatter index of approximately 5\% for $H_\mathrm{s}$ values ranging from 1 to 5 m in the Jason-2 mission, which is part of the altimeter product under investigation. Beyond this range, they also observe a decreasing trend in the scatter index for Jason-2. Notably, both the model hindcast and our in situ data display a similar decreasing trend in scatter indices as $H_\mathrm{s}$ varies. It should be noted that \citet{Dodet_2022} and \citet{Abdalla_2011} employ the same dynamic collocation approach as used in our study.

\begin{figure*}[t]
  \centering
  \includegraphics[width=\textwidth]{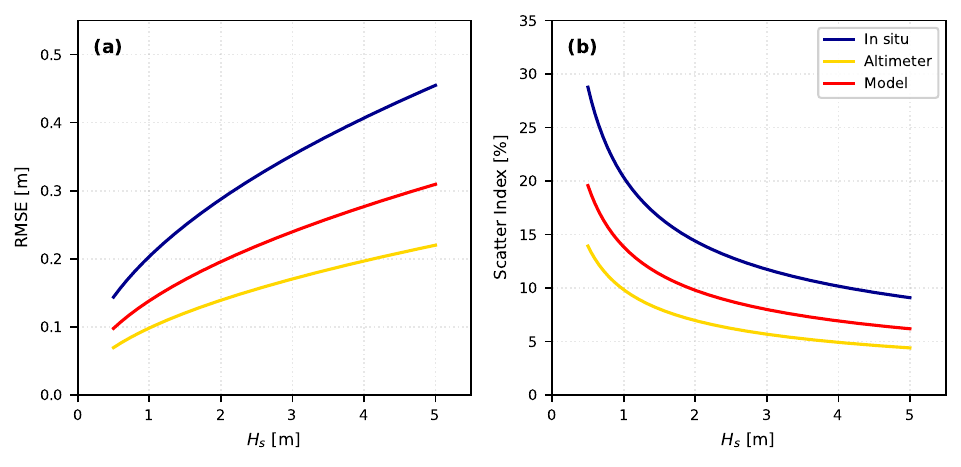}
  \caption{TC estimates of (a) the RMSE and (b) the scatter index as functions of $H_\mathrm{s}$}
  \label{fig:error_functions} 
\end{figure*}

\section{Discussion}

This study highlights several methodological challenges and limitations encountered when applying TC to significant wave height data. We demonstrated the importance of dynamic collocation for accurately matching in situ and satellite altimeter measurements. When applying the dynamic collocation, the choice of the maximum collocation distance requires a trade-off between ensuring homogeneity of the sea state measured by all three measurements, and the sample size. In our study region, this is constrained by the limited number of stations. This limitation might affect the robustness of error estimates, particularly when binning data relative to significant wave height. Additionally, scarcity of data for $H_\mathrm{s} > 5$ m restricts our analysis to this threshold. The concentration of measuring stations in the North Sea makes our error estimates region-specific and may limit their applicability to other areas. Nonetheless, while this study provides estimates of measurement errors, its primary aim is to offer methodological guidance for the future application of TC, rather than conducting an in-depth validation of the NORA3 wave model hindcast. \newline

We further developed the error model for TC validation of significant wave height, showing that adopting the square root error model considerably reduces the heteroscedasticity of the errors compared to the standard error model. However, this approach does not correct heteroscedasticity equally across all three measurements. It constrains the RMSE estimates for all three measurements of $H_\mathrm{s}$ to follow a square root dependence on $H_\mathrm{s}$. Nevertheless, it provides a better compromise among the datasets than assuming a constant RMSE and is more consistent with the assumptions of triple collocation analysis overall. For our dataset, the family of error models defined in (\ref{eq:tc}) provided a relevant error model for each system. Further investigation is needed to determine whether this approach remains valid for $H_\mathrm{s} > 5$ m, which could not be included due to data limitations. For other variables, alternative error models might be more suitable, as shown in \citep{Alemohammad_2015}, who applied a logarithmic transform to better fit precipitation measurements and their error properties. \newline

We assessed the representativeness error, $r^2$, arising from differences in resolution between in situ and satellite altimeter measurements and the model, using spatial variance analysis \citep{vogelzang2015spatial}. For $H_s$, an upper bound of $r^2$ has previously been estimated by \citet{Caires_2003}. Several triple collocation studies for $H_\mathrm{s}$ have relied on the use of super observations \citep{Janssen_2007,Abdalla_2011,Dodet_2022}. Our results show, however, that achieving consistent resolution across all three measurements is not straightforward. Spatial variance analysis reveals that the model does not resolve all processes beyond its nominal resolution. To match its effective resolution, in situ and altimeter systems required smoothing over more than 20 observations, which expectedly make the respective super-observations random errors lower than the RMSE of the full-resolution measurements. \newline

Correcting the RMSE estimates with $r^2$ avoids super-obbing, however, it relies on its correct estimate for the common true signal in the in situ and satellite altimeter. We attempted to verify this, and elaborated temporal and spatial variance analysis, which did not provide clear evidence for equivalence between spatial and temporal resolution. Further investigation of the spatial and temporal variance comparisons on a broader domain than that of NORA3 could help better establish the relationship between the resolutions of the three types of systems, in situ, altimeter and model. \citet{Gruber_2016} proposed a correction with the representativeness error when the three measurements have different resolutions. However, this requires accurate knowledge of each system's resolution to use as weights in the error variance estimates, as well as prior knowledge of the spatial characteristics of the variable under study.
More complex error model, such as that of \citet{jiang2023random}, distinguish between random, environmental and representativeness error, but require solving additional terms and making further assumptions. Spatial variance analysis for estimation of the representativeness error, as we presented and exploiting differences, could also be relevant in such a framework.

\section{Conclusions}

This study provides several practical recommendations for the application of TC to significant wave height measurements. First, we emphasize the importance of using advanced filtering methods, such as dynamic collocation, to ensure that all measurements represent the same sea state. Attention must be paid to the choice of collocation distance and to securing a sufficiently large sample of triplets to guarantee the statistical robustness of the analysis. \newline

Heteroscedasticity in measurement errors should not be overlooked, particularly when error estimates are intended for specific ranges of the data. We introduce a family of exponent error models to address this issue and demonstrate, for our dataset, that the square root transform most effectively corrects for heteroscedasticity. This approach also facilitates straightforward back-transformation of error estimates to the original $H_\mathrm{s}$ domain, yielding interpretable error functions. We recommend that model selection be systematically tested as the optimal error model may differ across datasets. To this end, we propose the use of the MARD as a diagnostic for comparing heteroscedasticity across candidate models. \newline

Finally, the treatment of differences in spatial and temporal resolution among measurement systems should be guided by the intended application.  If the model product has a coarser effective resolution than the other measurement systems and the goal is to characterize the model's intrinsic error, representativeness error must be quantified, potentially via spatial variance analysis as described here. Alternatively, when super observations are constructed for comparison, TC can be applied directly to these smoothed data, but careful evaluation of the equivalence in resolution between super observations and model output is essential. \newline

Collectively, these recommendations aim to promote rigorous and transparent use of triple collocation for uncertainty assessment of $H_\mathrm{s}$ measurements. We implemented all described methodologies in an open-source Python package, “wavy” (\citet{Bohlinger_2019}; \url{https://github.com/bohlinger/wavy}) and hope to facilitate the use of TC, and further exploration of the error characteristics.

\clearpage
\acknowledgments

This research has been funded by the Norwegian Research Council as part of projects FORESEE (grant No. 334188) and B-WAVES (grant No. 344357), as well as the Norwegian Space Agency as part of the project COSY (grant 74CO2222). This work was also supported by a research stay fellowship from the Research Council of Norway for F.C., part of the project FORESEE (Grant No. 334188), hosted at the Royal Netherlands Meteorological Institute (KNMI). The authors thank the members of the Active Instruments group for their insightful discussions, valuable feedback, and technical support during the preparation of this paper. The authors acknowledge the use of Google Gemini for assistance with figure formatting and OpenAI ChatGPT 4.1 for refining language clarity during manuscript preparation. All AI-assisted revisions were carefully audited by the authors, who take full responsibility for the scientific content and integrity of this work.

%
%
\datastatement


The datasets, scripts, and software tools utilized in this study are publicly available and can be accessed through the following sources:

1. NORA3 Wave Hindcast Data: The NORA3 model hindcast datasets are openly accessible via the Norwegian Meteorological Institute THREDDS Data Server at \url{https://thredds.met.no/thredds/catalog/projects/windsurfer.html}.

2. CMEMS In Situ Wave Observations: The Global Ocean - Delayed Mode Wave product (INSITU\_GLO\_WAV\_DISCRETE\_MY\_013\_045) used in this study is publicly available from the E.U. Copernicus Marine Service Information (CMEMS) Marine Data Store (MDS) at \url{https://doi.org/10.17882/70345}.

3. Satellite Altimeter Data: The ESA Sea State Climate Change Initiative (CCI) version 4 satellite altimeter dataset was extracted and downloaded from the Ifremer ESA Sea State CCI data portal at \url{https://cci-seastate.ifremer.fr/}.

4. Integrated Methods \& Open-Source Software: The core evaluation and analysis methods applied in this study are integrated into the open-source Python package \texttt{wavy}. The software source code is hosted on GitHub at \url{https://github.com/bohlinger/wavy}, and documentation is available at \url{https://wavyopen.readthedocs.io}.

5. Analysis Scripts and Processed Data: The data processing and visualization scripts used to generate the figures, as well as input datasets are preserved and accessible via the dedicated GitHub repository at \url{https://github.com/fcollas/tc-collas-et-al-jtech-replication}.

%

\appendix

In section~\ref{sec:r2}\ref{subsec:spatial_variance}, we present how to estimate the $r^2$ using the spatial variance approach. This method was adapted from the spectral analysis approach to estimate the $r^2$ as described in \citet{Vogelzang_2011}. We present here the comparison of the estimates from both spectral and spatial variance analysis. \newline

To compute the spectra of $H_\mathrm{s}$ measurements, we adapted the guidelines for wind spectra provided in \citet{Vogelzang_2010}. For both the altimeter and the in situ, and respective collocated model values, non overlapping blocks of 128 consecutive measurements were selected. A Hann window was applied to each block, before applying a Fast Fourier transform to estimate the spectra for each block. An average spectra was then calculated over the spectra from each separate block. In \citet{Vogelzang_2011}  the $r^2$ value for each domain (spatial or temporal) is then calculated by integration of the difference from the resolution of the altimeter measurement (or respectively the in situ measurement), to the resolution at which the model start to stop resolving processes that the altimeter still resolves (respectively the in situ measurement), also defined as $s_z$ in section~\ref{sec:r2}\ref{subsec:spatial_variance}. \newline

To have an equivalent of the spatial variance, using the power spectra, the different nature of how each one are calculated must be taken into account. Indeed, the spectra decomposes the energy strictly between the frequencies or scales based on blocks of size of 128 consecutive measurements. The variance analysis on the other hand, decomposes the signal into blocks of varying size, up to a maximum of 128 consecutive measurements. It results that the variance analysis do not isolate specific scales but measure the cumulative variance contained up until a given scale depending on the size of the block. By separating into blocks, some larger scale processes can be interpreted as variance at lower scale and, conversely, some lower scale variability can be cut off when splitting the signal into blocks. This has to be taken into account to make an equivalence between the spectral and the variance analysis. 
In \citet{vogelzang2015spatial}, the spatial variance $V_s$ is also defined as:
\begin{equation}\label{eq:var_tot}
    V_s = \sigma^2_{tot} - \overline{V_s}
\end{equation}
Where $\sigma^2_{tot}$ is the total variance and $\overline{V_s}$ is the variance for scales larger than $s$. By Parseval's theorem \citep{oppenheim2010discrete}, the total variance is the integral of the power spectrum over all frequencies. 
\begin{equation}
    \sigma^2_{\text{tot}} = \int_{k_{min}}^{k_{max}} 2P(k) dk
\end{equation}
Where $P$ denotes the one-sided power spectrum, and $k=\frac{1}{s}$. Theoretically, $k_{min}=0$ and $k_{max}=+\infty$ but in practice we will consider $k_{min}=\frac{1}{s_{max}}$ with $s_{max}=128\times6.3$ km and $k_{max}=\frac{1}{s_{min}}$ with $s_{min}=6.3$ km for the spatial domain here. 
Now $\overline{V_s}$ which represents the variance at scales larger than $s$ can be interpreted as the variance of the average of each block used to calculate $V_s$. Indeed, while $V_s$ measures the local variance of the blocks of scale $s$, $\overline{V_s}$ measures the variance between these block when filtering their local variance. This can be formalized as applying a boxcar window of size $s$ to the time series. In the frequency domain the power, applying a boxcar window is equivalent to multiplying the power spectra by the sinc-squared function \citep{oppenheim2010discrete}. 
\begin{equation}
    \overline{V_{s}} = \int_{k_{min}}^{k_{max}} 2P(k) \text{sinc}^2(\pi k s) dk
\end{equation}
Replacing the terms in (\ref{eq:var_tot}), it yields:
\begin{equation}\label{eq:equivalent_spectral_variance}
V_{s} = \int_{k_{min}}^{k_{max}} 2P(k)\left( 1-  \text{sinc}^2(\pi k s) \right)dk
\end{equation}

\begin{figure*}[t]
  \centering
  \includegraphics[width=\textwidth]{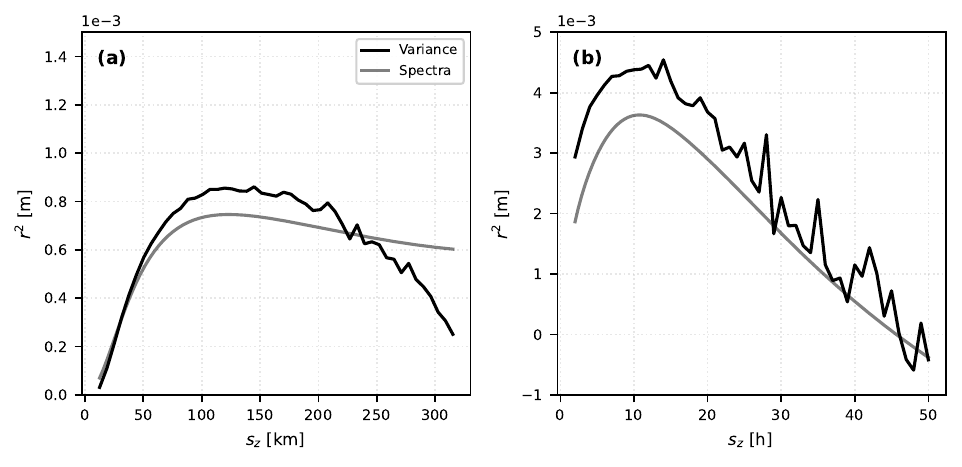}
  \caption{Comparison of $r^2$ estimates obtained with the spatial variance analysis and the spectral analysis in (a) the spatial domain, comparing altimeter measurements with the model, and (b) the temporal domain, comparing in situ measurements with the model.}
  \label{fig:spectral_analysis}
\end{figure*}

Figure~\ref{fig:spectral_analysis} presents the $r^2$ as a function of $s_z$ derivated from the spectral analysis, as described above, for both spatial (a) and temporal domain (b), along with the estimates obtained with the spatial variance analysis. Note that the estimates for the $r^2$ estimates from spatial variance analysis presented, are those obtained in section~\ref{sec:r2}\ref{subsec:spatial_variance} and section~\ref{sec:r2}\ref{subsec:temporal_variance}, prior to any adjustment as described in section~\ref{sec:r2}\ref{subsec:adj_r2}. In both domains, the $r^2$ estimates obtained from the variance and spectral analyses are of comparable magnitude, with maxima occurring at similar scales. However, the variance analysis tends to yields higher $r^2$ values than the spectral analysis around the scales corresponding to the maxima. This discrepancy may arise from the practical limitations on the integration bounds in (\ref{eq:equivalent_spectral_variance}), which are necessarily finite in application but theoretically extend from 0 to $+\infty$. Furthermore, the spectral analysis employs fixed-size blocks of consecutive values at each scale, whereas the variance analysis utilizes blocks of varying size. As a result, the two methods do not estimate the variance from identical data subsets, which may also contribute to the observed differences.

%



\bibliographystyle{ametsocV6}
\bibliography{references}

\end{document}